\documentclass[12pt]{article}
\usepackage{amsmath,amssymb,amsthm}
\usepackage[T1]{fontenc}
\usepackage[utf8]{inputenc}
\IfFileExists{lmodern.sty}{\usepackage{lmodern}}{}
\usepackage{graphicx}
\usepackage{booktabs}
\usepackage{natbib}
\usepackage{url}
\usepackage[colorlinks=true,linkcolor=blue,citecolor=blue,urlcolor=blue]{hyperref}
\hypersetup{pdftitle={Dependence Maps for Time Series}}

\newtheorem{proposition}{Proposition}
\newtheorem{definition}{Definition}
\theoremstyle{remark}

\providecommand{\anon}{1}  
\if1\anon\hypersetup{pdfauthor={Ivan Medovikov}}\fi

\begin{document}

\def\spacingset#1{\renewcommand{\baselinestretch}%
{#1}\small\normalsize} \spacingset{1}

\if1\anon
{
  \title{\bf Dependence Maps for Time Series}
  \author{Ivan Medovikov\thanks{Corresponding author: imedovikov@brocku.ca; ORCID: 0000-0002-9322-0410. }\hspace{.2cm}\\
    Department of Economics, Brock University}
  \maketitle
} \fi

\if0\anon
{
  \bigskip
  \bigskip
  \bigskip
  \begin{center}
    {\LARGE\bf Dependence Maps for Time Series}
  \end{center}
  \medskip
} \fi

\bigskip
\begin{abstract}
A dependence map gives a visual description of where in their joint distribution two variables are related by graphing the standardized deviation of their empirical copula from independence. Existing inference for such maps assumes independent observations. Here, we extend dependence maps to time series. We show that, for two independent stationary series, the variance of each cell is a Bartlett-type sum of products of the autocorrelations of two indicator series, and derive the joint Gaussian limit of the map. Since this long-run variance factorizes, a first-order approximation to the mean squared error of its estimator is minimized by a lag that grows like $n^{2/3}$ rather than $n^{1/3}$, and in simulations simultaneous critical values based on this lag control the family-wise error rate much better than a standard plug-in rule. When the series share deterministic cycles the long-run variance cannot be estimated, and seasonal adjustment then gives rejection rates of 4\% to 8\% in simulations if the seasonal model captures the shared cycles, yet can bias the map significantly if it does not. As an application, we use the maps to study price formation in the wholesale electricity market in New York, and make them available as a Python package.
\end{abstract}

\noindent%
\vfill

\newpage
\spacingset{1.8} 

\section{Introduction}
\label{sec:intro}

Scatter plots are usually the first step in the analysis of how two variables are related, and for linear and, more generally, monotone relationships they work reasonably well. For other types of dependence they can be fairly difficult to read. Figure~\ref{fig:copulas} shows four samples of $5{,}000$ observations each, plotted on the scale of their ranks: a sample under independence and samples from a Gaussian copula, from a Student $t$ copula with zero correlation and three degrees of freedom -- so featuring symmetric tail dependence, and from a Clayton copula. The first and third scatter plots are hard to tell apart, even though the third sample contains a strong dependence confined to the corners of the unit square. Summary measures such as, for example, Spearman's $\rho$ cannot indicate in which part of the distribution two variables are related, and in many applications this is precisely the question of interest. In electricity markets, for example, both positive and negative demand extremes can lead to significant yet very different price responses. High demand can lead to high prices for the consumer, while extremely low demand can effectively impose costs on the producer, as wholesale power prices can turn negative in response to grid congestion.

A simple way to answer such questions was proposed by \citet{ledwina2014,ledwina2015}, who introduced the quantile dependence function
\begin{equation}
\label{eq:q}
q(u, v) = \frac{C(u, v) - uv}{\sqrt{uv(1 - u)(1 - v)}}, \qquad (u, v) \in (0, 1)^2,
\end{equation}
where $C$ is the copula of $(X, Y)$, showed, following \citet{ledwina2014pqd}, that $q(u, v)$ is the correlation between the indicators of $X$ and $Y$ falling below their $u$- and $v$-quantiles, and displayed its rank-based estimates on a grid as heat maps. Related statistics were used by \citet{ledwina2014pqd} to test for positive quadrant dependence, and \citet{cmiel2020} and \citet{cmiel2026} developed tests and diagnostic displays based on refined estimators of $q$. Interestingly, as noted by \citet{ledwina2014}, the values of the chi-plot of \citet{fisher1985} are essentially the same statistic evaluated at the sample points. Following \citet{jones2003}, who used the term for a similar display of the local dependence function of \citet{holland1987} and \citet{jones1996}, we refer to the standardized estimate of $q$ on a grid as a dependence map. Other graphical tools include, for example, the Kendall plot \citep{genest2003}, the dependogram \citep{genest2004}, local Gaussian correlation \citep{tjostheim2013,berentsen2014} and kernel estimates of the copula density \citep{geenens2017}.

Apart from the cross-quantilogram discussed below, inference for dependence maps to-date assumes i.i.d.\ observations, while in economics and finance the data are, more often than not, time series. For persistent series the i.i.d.\ calibration can be badly misleading. In our application, for example, it overstates the typical cell of the hourly maps by a factor of about four after seasonal adjustment, and declares most cells significant. Inference under serial dependence has been developed for the empirical copula process \citep{bucher2013,bucher2016}, for local Gaussian correlation \citep{lacal2019}, for quantile spectra and coherency \citep{dette2015,barunik2019}, and for the cross-quantilogram of \citet{han2016}, which extends the quantilogram of \citet{linton2007} and at lag zero coincides with $q$ \citep{cmiel2020}. Its bootstrap and self-normalized inference, however, is developed for positive lags, assumes continuous distributions and does not impose independence of the two series. Tests of independence between two time series based on cross-correlations go back to \citet{haugh1976} and \citet{hong1996}, with extensions to ``tail'' events at nonzero lags by \citet{hong2009}. A different route, taken for copula-based tests by \citet{duchesne2012} and \citet{ghoudi2026}, is to filter each series and test the independence of the estimated innovations. This changes the question from the dependence between the series to the dependence between their innovations, while in this paper we study the series themselves. To our knowledge, none of these approaches gives an explicit, factorized null covariance with simultaneous critical values for the whole map of contemporaneous quantile dependence between two serially dependent series.

The aim of this paper is to fill this gap. On the theoretical front, we show that, under independence of two stationary series, the variance of each cell of the map is a sum of products of the autocorrelations of two indicator series, an analog of the classical result of \citet{bartlett1935,bartlett1946} for the correlation of two independent series, and we derive the joint Gaussian limit of the map. This leads to a lag-adjusted map with simultaneous critical values from a Gaussian approximation, which we show to be asymptotically valid for a deterministic truncation lag that grows with $n$. Our particular interest lies in the estimation of the long-run variance of each cell. Since it factorizes into products of two autocorrelation functions estimated from independent series, its estimation error grows much more slowly with the truncation lag than that of the widely-used heteroskedasticity and autocorrelation consistent (HAC) estimator, and, to first order, the lag that minimizes its mean squared error grows like $n^{2/3}$ rather than $n^{1/3}$. Standard plug-in rules therefore select lags that, at least for persistent series, are far too short. We propose a plug-in approximation to the longer lag and compare the resulting calibration with circular shifts and the stationary bootstrap. We also argue that when the two series share deterministic cycles the long-run variance cannot be estimated, while seasonal adjustment of both series largely restores the calibration in simulations, provided that the seasonal model captures the shared cycles. Ties, which matter for prices that are fixed for several days at a time, are handled through attained quantile levels, and under i.i.d.\ sampling the moments of the map are exact for any pattern of ties. The map is also related to tests of independence, as its integrated square is a discretized Cram\'{e}r--von Mises statistic with Anderson--Darling type weights, which links it to the weighted tests of \citet{medovikov2016}. It extends to random vectors in the spirit of the vector dependence measure of \citet{medovikov2017} and the multivariate extension of $q$ by \citet{cmiel2026}.

On the empirical front, we illustrate the maps using hourly day-ahead electricity prices in four zones of the New York Independent System Operator (NYISO) between 2022 and 2024. Without seasonal adjustment, the estimated long-run variance keeps growing with the truncation lag, and critical values from the two calibrations differ by a factor of two to more than three. After adjustment both are much more stable and nearly agree. Interestingly, the dominance of the lower tail in the relationship between load and price in New York City, which is pronounced in the raw maps, appears to be largely an effect of seasonal and slow-moving variation in prices, which in the raw series masks the joint upper tail, while hours that are cold for their time of year are strongly associated with high prices. Other features of the adjusted maps depend, to an extent, on the choice of the seasonal model, and we report their sensitivity to it.

The rest of this paper is organized as follows. Section~\ref{sec:maps} defines the dependence map, and Section~\ref{sec:inference} develops inference for i.i.d.\ and serially dependent data. Section~\ref{sec:simulation} reports simulation evidence, Section~\ref{sec:application} contains the NYISO application, Section~\ref{sec:software} describes the software, and Section~\ref{sec:discussion} concludes. Proofs are given in the Supplementary Material.

\section{Dependence maps}
\label{sec:maps}

\subsection{Definition}

Let $(X, Y)$ be a random vector with marginal distribution functions $F$ and $G$. When $F$ and $G$ are continuous, the copula $C$ of $(X, Y)$ is the joint distribution function of $(F(X), G(Y))$ \citep{sklar1959,nelsen2006}, and $X$ and $Y$ are independent if and only if $C(u, v) = uv$. Given observations $(X_1, Y_1), \ldots, (X_n, Y_n)$, let $\hat{U}_i = F_n(X_i)$ and $\hat{V}_i = G_n(Y_i)$ be the pseudo-observations, where $F_n$ and $G_n$ are the marginal empirical distribution functions, so that with ties each observation receives the largest rank in its group. The empirical copula \citep{ruschendorf1976,deheuvels1979} is
\begin{equation}
\label{eq:empirical_copula}
C_n(u, v) = \frac{1}{n} \sum_{i=1}^{n} \mathbb{I}(\hat{U}_i \le u, \hat{V}_i \le v), \qquad (u, v) \in [0,1]^2.
\end{equation}

Let $0 < u_1 < \cdots < u_g < 1$ and $0 < v_1 < \cdots < v_h < 1$ be two sets of quantile levels, and let $\Gamma = \{u_1, \ldots, u_g\} \times \{v_1, \ldots, v_h\}$ be the grid on which the map is evaluated. In the examples below we use the $19 \times 19$ grid with $u_k = v_k = 0.05k$. For each level $u$ let $a_n(u) = n^{-1} \sum_{i} \mathbb{I}(\hat{U}_i \le u)$ denote the proportion of observations of $X$ that do not exceed its empirical $u$-quantile, and define $b_n(v)$ in the same way for $Y$. Without ties $a_n(u) = \lfloor nu \rfloor / n$, while with ties $a_n(u)$ is the largest proportion attainable by the data that does not exceed $u$.

\begin{definition}
The dependence map of $(X_1, Y_1), \ldots, (X_n, Y_n)$ on the grid $\Gamma$ is the collection of statistics
\begin{equation}
\label{eq:map}
Z_n(u, v) = \frac{\sqrt{n}\,\{C_n(u, v) - a_n(u) b_n(v)\}}{\sqrt{a_n(u)\{1 - a_n(u)\}\, b_n(v)\{1 - b_n(v)\}}}, \qquad (u, v) \in \Gamma.
\end{equation}
\end{definition}

\begin{figure}[p]
\centering
\includegraphics[width=0.985\textwidth]{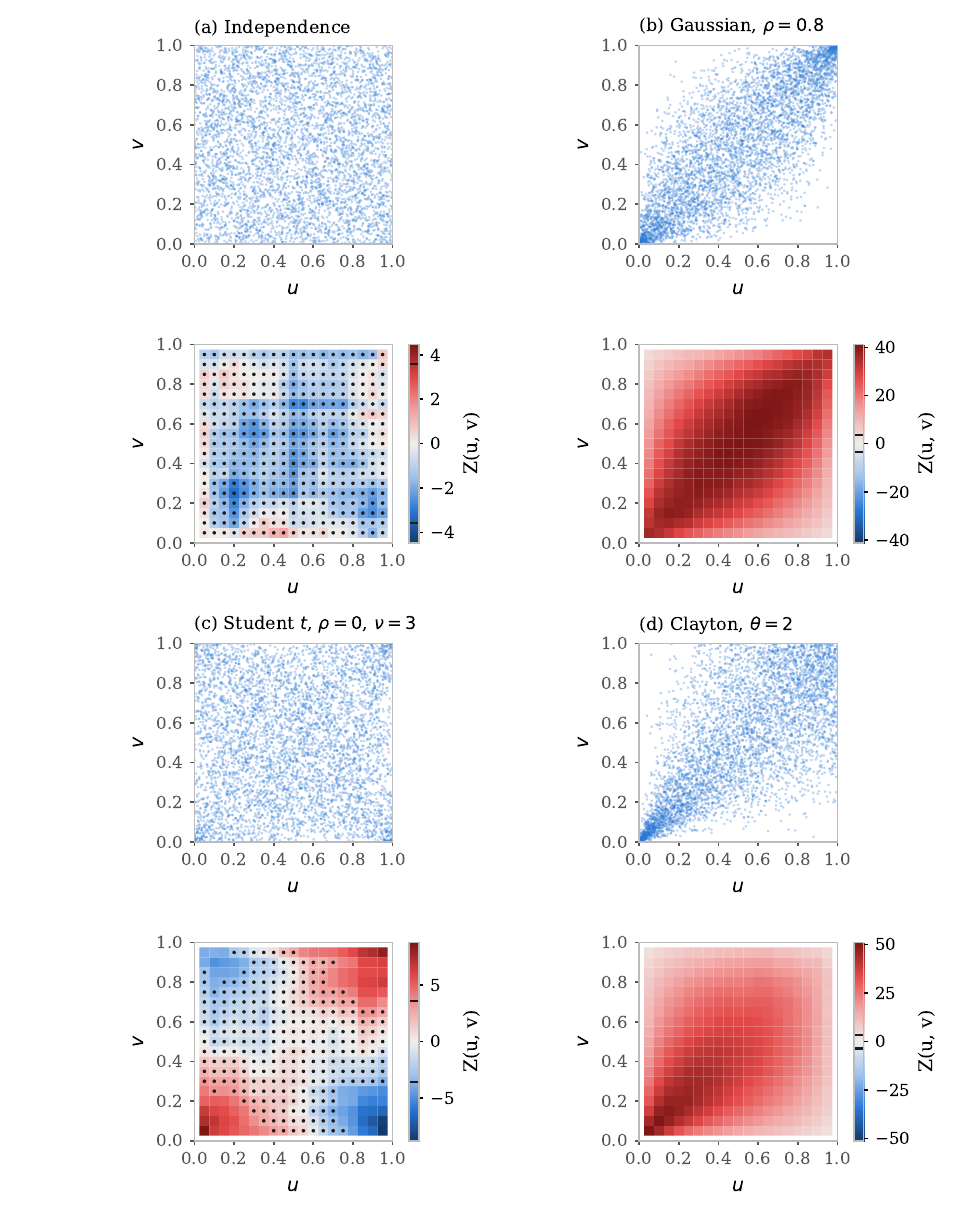}
\caption{Pseudo-observations and dependence maps for samples of $n = 5{,}000$ from four copulas, with the map of each sample shown below its scatter plot. Dots mark cells that are not significant at the 5\% level after adjusting for the $361$ cells of the map (Section~\ref{sec:simultaneous}).}
\label{fig:copulas}
\end{figure}

For continuous data, $Z_n(u, v)/\sqrt{n}$ estimates $q(u, v)$ in (\ref{eq:q}), and the estimator differs from the rank estimator of \citet{ledwina2014,ledwina2015} only by terms of order $n^{-1}$. The use of the attained levels $a_n$ and $b_n$ in place of $u$ and $v$ ensures that the statistic retains its interpretation in the next subsection exactly, rather than approximately, when the data are discrete or rounded. Grid points at which ties produce the same attained level are merged, and levels with $a_n(u) = 0$ or $a_n(u) = 1$ are dropped. The map is invariant to strictly increasing transformations of either variable, and a strictly decreasing transformation of one variable changes the sign of every cell. We display the map as a grid of cells colored on a diverging scale, with red for positive and blue for negative values, and mark the cells that are not significant at a chosen simultaneous level (Section~\ref{sec:inference}). Figure~\ref{fig:copulas} shows the maps of the four samples, each below the scatter plot of the corresponding sample.

\subsection{Interpretation}
\label{sec:interpretation}

For a cell $(u, v)$, let $A_i = \mathbb{I}(\hat{U}_i \le u)$ and $B_i = \mathbb{I}(\hat{V}_i \le v)$. The four combinations of $A_i$ and $B_i$ form a $2 \times 2$ contingency table with cell proportions $p_{11} = C_n(u, v)$ and margins $a_n(u)$ and $b_n(v)$, and $C_n(u, v) - a_n(u) b_n(v)$ and $a_n(u)\{1 - a_n(u)\} b_n(v)\{1 - b_n(v)\}$ are the sample covariance of $A_i$ and $B_i$ and the product of their sample variances. The following is therefore the sample counterpart of the correlation interpretation of $q$ given by \citet{ledwina2014pqd} and \citet{ledwina2014,ledwina2015}.

\begin{proposition}
\label{prop:phi}
For every $(u, v) \in \Gamma$, $Z_n(u, v) = \sqrt{n}\, \phi_n(u, v)$, where $\phi_n(u, v)$ is the phi coefficient of the $2 \times 2$ table formed by $A_1, \ldots, A_n$ and $B_1, \ldots, B_n$, and $Z_n(u, v)^2$ equals the Pearson $\chi^2$ statistic of that table. In addition,
\begin{equation}
\label{eq:orthants}
C_n(u, v) - a b = \bar{C}_n(u, v) - (1 - a)(1 - b) = -\{ P_n(\hat{U} \le u, \hat{V} > v) - a(1 - b) \},
\end{equation}
where $a = a_n(u)$, $b = b_n(v)$, $\bar{C}_n(u, v)$ is the proportion of observations with $\hat{U}_i > u$ and $\hat{V}_i > v$, and $P_n$ denotes the empirical measure of the pseudo-observations.
\end{proposition}

A positive value of $Z_n(u, v)$ means that the lower-left and upper-right quadrants defined by the point $(u, v)$ contain more observations than they would under independence, and the off-diagonal quadrants fewer. This is a sample version of the inequality $C(u, v) \ge uv$ that defines positive quadrant dependence in the sense of \citet{lehmann1966}, evaluated at the single point $(u, v)$. By (\ref{eq:orthants}), a cell close to the upper-right corner of the map describes the joint upper tail, a cell close to the lower-left corner the joint lower tail, and cells in the off-diagonal corners describe the association between extremes of opposite sign. For example, $Z_n(0.05, 0.95) < 0$ means that observations in the lowest 5\% of $X$ are over-represented among the highest 5\% of $Y$. Note that the sign carries information. A relationship in which $Y$ is high when $X$ is either low or high gives negative values on one side of the map and positive values on the other, as in the temperature example of Section~\ref{sec:application}.

The phi coefficient $\phi_n = Z_n/\sqrt{n}$ can serve as a measure of effect size, although its attainable range is restricted by the margins of the table \citep[see the bounds in][]{ledwina2014}, so that we use $Z_n$ as the primary display.

\subsection{Relation to tests of independence}
\label{sec:relation}

Averaging the squared map over the grid gives
\begin{equation}
\label{eq:ad}
\frac{1}{gh} \sum_{(u, v) \in \Gamma} Z_n(u, v)^2 \approx \frac{n}{gh} \sum_{(u, v) \in \Gamma} \frac{\{C_n(u, v) - uv\}^2}{u(1 - u) v(1 - v)},
\end{equation}
that is a discretized Cram\'{e}r--von Mises functional of the empirical copula process with Anderson--Darling type weights. These weights are not integrable over the unit square, and \citet{medovikov2016}, who studies Cram\'{e}r--von Mises functionals with bounded and integrable weights, notes that the corresponding statistic does not exist in that framework. Its sample version over the whole unit square is also infinite, as $C_n(u, v) - uv$ does not vanish when $u$ or $v$ approaches one. Evaluating the functional on a grid that is bounded away from the edges avoids this difficulty, and \citet{cmiel2020} avoid it with a modified estimator and a region of integration that excludes the four corners, so that their weighted $L_2$ statistic is closely related to the integrated map. The unweighted functional $n \int\!\!\int (C_n - uv)^2$ goes back to \citet{blum1961} and was studied by \citet{deheuvels1981} and \citet{genest2004}. It is, up to a constant, the sample version of Hoeffding's $\Phi^2$ \citep{hoeffding1940}, whose multivariate version was proposed by \citet{gaisser2010} and whose extension to dependence between random vectors was considered in \citet{medovikov2017}. The largest absolute cell of the map is the corresponding sup-norm statistic, used for $q$ by \citet{ledwina2014,ledwina2015} and studied by \citet{cmiel2020} and \citet{cmiel2026}. The integrated statistics summarize dependence anywhere in the unit square in a single number, while the map shows where in the unit square the dependence is located.

\section{Inference}
\label{sec:inference}

\subsection{Independent observations}

A dependence map consists of $gh$ statistics computed from the same data, and some of its cells will appear large by chance even under independence. The independence map in Figure~\ref{fig:copulas} also shows that the cells do not behave independently of each other, and deviations of the same sign tend to appear in long horizontal and vertical ``streaks'', as cells with the same level $u$ share the indicator $A_i$, and cells with the same level $v$ share $B_i$. The following result describes the joint behavior of the map under independence.

\begin{proposition}
\label{prop:iid}
Suppose that $(X_1, Y_1), \ldots, (X_n, Y_n)$ are i.i.d.\ and that $X$ and $Y$ are independent. Let $a(u) = P\{F(X) \le u\}$ and $b(v) = P\{G(Y) \le v\}$, and suppose that $0 < a(u_k) < 1$ and $0 < b(v_l) < 1$ for all grid levels and that no grid level is a value taken by $F$ or $G$ at an atom, that is, $P\{F(X) = u_k\} = P\{G(Y) = v_l\} = 0$ for all $k$ and $l$, and that $P\{|F(X) - u_k| \le \varepsilon\}$ and $P\{|G(Y) - v_l| \le \varepsilon\}$ are $O(\varepsilon)$ as $\varepsilon \to 0$, which holds for continuous margins and for margins with finitely many atoms near each grid level. Then, as $n \to \infty$, the vector $\{Z_n(u, v)\}_{(u, v) \in \Gamma}$ converges in distribution to a centered Gaussian vector $\{Z(u, v)\}$ with
\begin{equation}
\label{eq:cov_iid}
\mathrm{Cov}\{Z(u, v), Z(u', v')\} = r_a(u, u')\, r_b(v, v'), \qquad r_a(u, u') = \frac{a \wedge a' - a a'}{\sqrt{a(1 - a) a'(1 - a')}},
\end{equation}
where $a = a(u)$, $a' = a(u')$, and $r_b$ is defined in the same way.
\end{proposition}

When $F$ and $G$ are continuous, $a(u) = u$ and $b(v) = v$, the conditions on the margins hold automatically, and (\ref{eq:cov_iid}) is the correlation function of the Brownian pillow, the limit of the empirical copula process under independence \citep{blum1961,fermanian2004,segers2012}. At a grid level that coincides with a value of $F$ or $G$ at an atom, the attained level does not converge, and the joint limit of the map is a mixture of Gaussian distributions. Each cell is nevertheless asymptotically standard normal, by the conditional argument below, and for continuous margins this was noted by \citet{ledwina2014,ledwina2015}, following \citet{fermanian2004}; see also \citet{cmiel2020}.

A finite-sample counterpart of Proposition~\ref{prop:iid} holds without any condition on the margins \citep[see also][for the empirical copula process of count data]{genest2014}. Under independence and i.i.d.\ sampling, conditionally on the sample of $X$ and on the unordered set of observed values of $Y$, the vector $(B_1, \ldots, B_n)$ is a uniformly random permutation relative to $(A_1, \ldots, A_n)$, and the moments of linear permutation statistics \citep{hajek1999} give
\begin{equation}
\label{eq:cov_perm}
E\{Z_n(u, v) \mid \cdot\} = 0, \qquad \mathrm{Cov}\{Z_n(u, v), Z_n(u', v') \mid \cdot\} = \frac{n}{n - 1}\, r_{a_n}(u, u')\, r_{b_n}(v, v'),
\end{equation}
where $r_{a_n}$ and $r_{b_n}$ are defined as in (\ref{eq:cov_iid}) with $a$ and $b$ replaced by the attained levels. These moments are exact for any pattern of ties, and conditionally on the margins the combinatorial central limit theorem of \citet{hoeffding1951}, applied to linear combinations of the cells, gives a Gaussian limit whenever the attained levels remain bounded away from zero and one. In particular, the simultaneous critical values of the next subsection, which are computed from the attained levels, remain asymptotically valid, conditionally on the margins, without either of the conditions on the margins in Proposition~\ref{prop:iid}.

\subsection{Simultaneous critical values}
\label{sec:simultaneous}

Let $M_n = \max_{(u, v) \in \Gamma} |Z_n(u, v)|$. By Proposition~\ref{prop:iid}, $M_n$ converges in distribution to $M = \max_{\Gamma} |Z(u, v)|$, whose distribution depends only on the levels $a(u_k)$ and $b(v_l)$, which are estimated by the attained levels. Its upper $\alpha$-quantile $c_\alpha$ can be computed to any desired accuracy by simulation, which is particularly simple here because the covariance matrix of $Z$ is the Kronecker product of the $g \times g$ matrix $R_a = [r_a(u_k, u_{k'})]$ and the $h \times h$ matrix $R_b = [r_b(v_l, v_{l'})]$. If $Q_a Q_a^{\top} = R_a$ and $Q_b Q_b^{\top} = R_b$, a draw from the limit is $Q_a E Q_b^{\top}$, where $E$ is a $g \times h$ matrix of independent standard normal variables. We mark cells with $|Z_n(u, v)| > c_\alpha$ as significant. Under independence, the probability that any cell is marked, the family-wise error rate (FWER), is then asymptotically $\alpha$, and $M_n > c_\alpha$ is an asymptotic level-$\alpha$ test of independence, which we refer to as the sup test. This is control of the FWER in the weak sense. Under alternatives, cells at which $C(u, v) = uv$ need not have the null variance, and strong control of the FWER would require a different calibration, which we do not pursue. For the $19 \times 19$ grid, $c_{0.05} = 3.57$, compared with $1.96$ for a single cell. \citet{cmiel2026} propose a global test based on the largest values over a finer grid, while their diagrams control the error rate within each of $100$ cells of a coarser display, and \citet{cmiel2025} construct critical surfaces that control the overall level of local tests over the whole map, in both cases for i.i.d.\ data.

For small samples the normal approximation is poor in the corner cells, where the expected count in the corresponding quadrant is $n\,u\,v$, or $n/400$ for the cell at $(0.05, 0.05)$. The critical value can then be obtained by randomly permuting $Y$ relative to $X$, which gives a test with an exact Monte Carlo $p$-value for any sample size and any pattern of ties.

\subsection{Serially dependent observations}
\label{sec:serial}

In many applications, including the one in Section~\ref{sec:application}, the observations form two time series, and the question of interest is whether the series are related at the same point in time. The i.i.d.\ calibration of the map is then not valid, because joint persistence in the two series changes, and typically inflates, the variance of every cell.

\begin{proposition}
\label{prop:serial}
Suppose that $\{X_t\}$ and $\{Y_t\}$ are strictly stationary and mutually independent, that each is $\alpha$-mixing, with coefficients $\alpha_X(\ell)$ and $\alpha_Y(\ell)$ such that $\sum_{\ell \ge 1} \alpha_X(\ell) < \infty$ and $\sum_{\ell \ge 1} \alpha_Y(\ell) < \infty$, and that the conditions of Proposition~\ref{prop:iid} on the grid levels hold with $a(u) = P\{F(X_t) \le u\}$ and $b(v) = P\{G(Y_t) \le v\}$. For a cell $(u, v)$, let $A_t = \mathbb{I}\{F(X_t) \le u\} - a$ and $B_t = \mathbb{I}\{G(Y_t) \le v\} - b$, where $a = a(u)$ and $b = b(v)$, with autocorrelation functions $\rho_A(\ell)$ and $\rho_B(\ell)$, and let $A'_t$, $B'_t$, $a'$ and $b'$ be defined in the same way for a cell $(u', v')$. Then $Z_n(u, v)$ converges in distribution to a normal variable with mean zero and variance
\begin{equation}
\label{eq:kappa}
\kappa(u, v) = 1 + 2 \sum_{\ell=1}^{\infty} \rho_A(\ell)\, \rho_B(\ell),
\end{equation}
and the vector $\{Z_n(u, v)\}_{\Gamma}$ converges to a centered Gaussian vector with covariance
\begin{equation}
\label{eq:cov_serial}
\frac{\sum_{\ell=-\infty}^{\infty} \gamma_{A A'}(\ell)\, \gamma_{B B'}(\ell)}{\sqrt{a(1-a)a'(1-a')b(1-b)b'(1-b')}},
\end{equation}
where $\gamma_{AA'}(\ell) = E(A_t A'_{t+\ell})$ is the cross-covariance of the indicator series at levels $u$ and $u'$, and $\gamma_{BB'}$ is defined in the same way.
\end{proposition}

Expression (\ref{eq:kappa}) is the analog, for the indicator series, of the classical result of \citet{bartlett1935,bartlett1946} on the variance of the sample correlation of two independent autocorrelated series, which motivates the prewhitening in the tests of \citet{haugh1976} and \citet{hong1996} and underlies the effective sample size corrections of \citet{bayley1946} and \citet{afyouni2019}, the latter of whom also study the truncation of the estimated sum. Proposition~\ref{prop:serial} can also be obtained, under stronger conditions, from the weak convergence of the empirical copula process under mixing \citep{bucher2013}, and the dependent multiplier bootstrap of \citet{bucher2016} gives an alternative calibration of sup-norm statistics. In our view, its usefulness here lies in the explicit, factorized form of the null covariance, which leads to the estimator and lag rule below. The factor $\kappa(u, v)$ equals one when either indicator series is serially uncorrelated and can be smaller than one when the autocorrelations of the two series have opposite signs, but it is large when both series are persistent in the same region of the map. Note that $\kappa$ varies over the map. For two series with persistent volatility, for example, the indicators are autocorrelated in the tails but not at the median, so that $\kappa$ can differ from one in the corners of the map while being close to one at its center.

\subsection{Estimating the long-run variance}
\label{sec:lag}

The factor $\kappa(u, v)$ can be estimated by
\begin{equation}
\label{eq:kappa_hat}
\hat{\kappa}(u, v) = 1 + 2 \sum_{\ell=1}^{L} \left(1 - \frac{\ell}{L + 1}\right) \hat{\rho}_A(\ell)\, \hat{\rho}_B(\ell),
\end{equation}
where $\hat{\rho}_A$ and $\hat{\rho}_B$ are the sample autocorrelations of the indicator series $\mathbb{I}(\hat{U}_t \le u)$ and $\mathbb{I}(\hat{V}_t \le v)$, computed with divisor $n$, and the weights are the Bartlett weights used by \citet{newey1987}. Since the two sample autocorrelation sequences and the Bartlett weights are positive semidefinite sequences, so is their product by the Schur product theorem, and since this product vanishes beyond lag $L$, its sum is nonnegative, which ensures that $\hat{\kappa} \ge 0$. The lag-adjusted map is $Z_n(u, v)/\hat{\kappa}(u, v)^{1/2}$. Simultaneous critical values for it are obtained as in Section~\ref{sec:simultaneous} by simulating a Gaussian vector whose covariance is the Bartlett-weighted sample counterpart of (\ref{eq:cov_serial}), a null-restricted HAC estimate, normalized to unit diagonal. The normalization is consistent with $\hat{\kappa}$, since the diagonal of the HAC estimate divided by $a_n(1 - a_n) b_n(1 - b_n)$ equals $\hat{\kappa}$. The following result shows that these critical values are asymptotically valid for a deterministic truncation lag.

\begin{proposition}
\label{prop:consistency}
Suppose that the conditions of Proposition~\ref{prop:serial} hold, that the joint fourth-order cumulants of the indicator series of $X$ at the grid levels, and those of $Y$, are absolutely summable, that $\kappa(u, v) > 0$ for every cell, and that the truncation lag $L$ is a deterministic sequence with $L \to \infty$ and $L/n \to 0$. Then $\hat{\kappa}(u, v) \to \kappa(u, v)$ in probability for every cell, the normalized HAC estimate converges in probability to the correlation matrix of the limit in Proposition~\ref{prop:serial}, and the simultaneous critical values of the lag-adjusted map control the FWER asymptotically at level $\alpha$ under independence.
\end{proposition}

To first order, the variance of $\hat{\kappa}$ is of order $n^{-1} + L n^{-2}$, compared with order $L n^{-1}$ for the Bartlett estimator of the long-run variance of a single series. The reason is that the estimation errors of $\hat{\rho}_A(\ell)$ and $\hat{\rho}_B(\ell)$ are independent, so that the term in which they multiply each other is of order $n^{-1}$ for each lag, rather than of order $n^{-1/2}$. This has a practical consequence for the choice of $L$. Writing $S_1 = \sum_{\ell \ge 1} \ell\, \rho_A(\ell)\rho_B(\ell)$, the bias of $\hat{\kappa}$ is approximately $-2S_1/(L + 1)$, as for any Bartlett estimator, apart from the truncation term $-2\sum_{\ell > L} \rho_A(\ell)\rho_B(\ell)$ and the bias of order $n^{-1}$ of the sample autocorrelations, while the part of its variance that increases with $L$ is approximately $(4/3)(L/n^2)\,\Psi$, where $\Psi = \sum_{d} \psi_A(d) \psi_B(d)$ and $\psi_A(d) = \sum_{k} \rho_A(k)\rho_A(k + d)$, with both sums over all integers and $\rho_A(0) = 1$ (see the Supplementary Material). The resulting approximation to the mean squared error is minimized by
\begin{equation}
\label{eq:Lopt}
L^* = \left(\frac{6 S_1^2}{\Psi}\right)^{1/3} n^{2/3},
\end{equation}
which grows like $n^{2/3}$, compared with $n^{1/3}$ for the Bartlett estimator of the long-run variance of a single series \citep{andrews1991}. The approximation ignores terms of order $(nL)^{-1}$, which are not negligible for moderate $n$, so that $L^*$ is a guide to the order of magnitude of the lag rather than its exact optimum. For two Gaussian AR(1) series with coefficient $0.9$ and $n = 2{,}000$, for example, $L^* = 165$ at the median, while an AR(1) plug-in rule adapted from \citet{andrews1991}, which uses the median over the grid of $|\hat{\rho}_A(1)\hat{\rho}_B(1)|$ as the autoregressive coefficient, capped at $0.99$, selects about $17$ lags. We approximate $L^*$ by fitting to each indicator autocorrelation function a geometric function $c\,r^{\ell}$ that matches its first two sample autocorrelations, with $r$ clipped to $[-0.99, 0.99]$, so that alternating autocorrelations are allowed, treating indicator series with $|\hat{\rho}(1)| \le 10^{-3}$ as serially uncorrelated, computing (\ref{eq:Lopt}) for each cell with the sums truncated at $20/(1 - \max|r|)$ lags, and taking the median over the grid, restricted to lie between $1$ and $n/4$. Note that the geometric fit approximates $L^*$ rather than estimating it, and at the population autocorrelations of the example above it gives $147$ rather than $165$. For the AR(1) series with positive coefficients and the cycle design of Section~\ref{sec:simulation} the resulting lag is about five to eleven times longer than the AR(1) plug-in lag, and for white noise it is small, typically between one and three. The plug-in lag is random, so that Proposition~\ref{prop:consistency} does not cover it, and the median over the grid can be too short when the serial dependence is confined to a few cells of the map, a case that we examine by simulation in Section~\ref{sec:simulation}. Figure~\ref{fig:kappa} in Section~\ref{sec:simulation} illustrates the effect of the lag on $\hat{\kappa}$.

\subsection{Resampling and seasonality}
\label{sec:resampling}

Two resampling procedures are natural alternatives to the Gaussian approximation. The first uses random circular shifts of one series relative to the other, $Y^{(s)}_t = Y_{(t + s) \bmod n}$, with $s$ drawn from $\{m, \ldots, n - m\}$ and $m = \lfloor n/10 \rfloor$, or taken over all of these values. Each shift preserves the serial dependence of both series and breaks any contemporaneous relationship between them, so that, heuristically, the distribution of $M_n$ over shifts approximates its null distribution. Shifts of this type originate in spatial statistics \citep{lotwick1982}, where they are also known as toroidal shifts \citep[see, for example,][]{harms2001}, and related shift tests of independence between time series have been justified by \citet{chwialkowski2014} and \citet{harris2020}, although their results do not cover the procedure used here. Only $n - 2m + 1$ distinct shifts exist, however, and neighboring shifts of persistent series give nearly identical statistics. The second procedure resamples each series separately by the stationary bootstrap of \citet{politis1994}, which preserves the serial dependence within blocks of random length. We compare both procedures with the Gaussian approximation in Section~\ref{sec:simulation}.

Many economic time series, including those in Section~\ref{sec:application}, contain deterministic daily, weekly or annual cycles. If two series share such a cycle, their marginal distributions vary over time in the same way, and the map, which pools observations over time, reflects this common variation even when the two series are otherwise independent. The indicator autocorrelations then do not decay, the sum in (\ref{eq:kappa}) diverges, and the variance of the map cannot be estimated. In practice $\hat{\kappa}$ keeps growing with $L$, and the resampling procedures fail in a different way, since the shifted or resampled series retain the common time variation of their marginal distributions. Shifts by a multiple of the period reproduce this common variation, and other shifts replace it with a common variation of a different sign or size, which inflates the shift distribution of $M_n$.

When the question of interest concerns the dependence beyond the shared cycles, we therefore recommend computing the map from seasonally adjusted series. We regress each series on dummy variables for a small number of seasonal factors and on smooth seasonal terms, and divide the residuals by a multiplicative scale model with one term for each seasonal factor, fitted by iterative proportional scaling, that is, by dividing by the root mean square within the levels of each factor in turn until all of these equal one. In our application the factors are the hour of the day combined with a weekend indicator and the calendar month, which allows the daily profile to change with the season, and the month of the sample, and the smooth terms are two annual harmonics of the day of the year. The resulting map describes, for example, whether a price that is high for its hour, season and month tends to coincide with a load that is high for its hour, season and month. Note that for such series the null hypothesis under which the map is centered is not only that the two series are independent, which also holds for the raw series in the simulations of Section~\ref{sec:seasonal_sim}, but also that their marginal distributions do not vary over time in a common way. If $\pi_t$ and $\tau_t$ denote the probabilities that the two series fall below the quantiles that define a cell, the mean of $C_n(u, v) - a_n b_n$ for independent series is approximately the time covariance $n^{-1}\sum_t (\pi_t - \bar{\pi})(\tau_t - \bar{\tau})$, which vanishes when either probability is constant over time. The adjusted map is therefore centered only if the seasonal model removes the common time variation of the two marginal distributions. A shared seasonal pattern left in the residuals, such as the variation of an annual cycle within a month that is modeled by monthly dummies alone, or a daily profile that changes with the season and is modeled by main effects only, biases the map, and for a fixed truncation lag the bias grows like $n^{1/2}$. The choice of the seasonal model therefore matters, and we report the sensitivity of our application to it.

A tempting alternative, ranking each series within small strata such as all combinations of hour and month, should be avoided, because the proportion of a stratum that falls below a pooled quantile then depends on the size of the stratum, which is the same for both series, and the map is biased under independence. We leave the formal theory for adjusted maps to future work, and our evidence here is the simulation in Section~\ref{sec:seasonal_sim}, which reproduces the calendar of our application.

\section{Simulation evidence}
\label{sec:simulation}

\subsection{Independent observations}

In Figure~\ref{fig:copulas}, the largest absolute cell of the independence map equals $3.18$, below the simultaneous critical value of $3.57$, even though the map contains visible streaks. The Gaussian and Clayton maps are significant in every cell, and the Student $t$ map shows positive values in the joint tails, negative values in the off-diagonal corners and no significant cells around the center, with a largest absolute cell of $8.78$, so that the dependence that is hard to see in the scatter plot is detected with a wide margin.

The power of related sup tests for i.i.d.\ data has been studied in a fair amount of detail by \citet{cmiel2020} and \citet{cmiel2026}, and we summarize only a short comparison, based on $1{,}000$ replications for each alternative and $2{,}000$ under independence, of the sup test with the integrated map, defined as the average of $Z_n^2$ over the grid in (\ref{eq:ad}), the Cram\'{e}r--von Mises statistic $n \int\!\!\int (C_n - uv)^2$, with the exact quantile of its limit \citep{blum1961}, and Spearman's $\rho_S$. Against a Student $t$ copula with zero correlation and $n = 500$, the four tests reject in 87\%, 53\%, 16\% and 9\% of samples, and against the nonmonotone relationship $Y = X^2 + 6\varepsilon$, with $X$ and $\varepsilon$ independent standard normal, in 48\%, 33\%, 17\% and 6\% for $n = 200$. Against a Gaussian copula with correlation $0.2$ and $n = 200$, where the dependence is spread over the whole unit square, the sup test rejects in 59\% of samples, compared with 75\% for the integrated map and 76\% for $\rho_S$. With Gaussian critical values the sup test is oversized for $n = 200$, with a rejection rate of 8.2\% under independence, because of the small expected counts in the corner cells, while with $300$ random permutations its rejection rate is 5.0\% in $500$ replications and its power against the Student $t$ alternative with $n = 200$ is 47\%, about twice the 22\% of the integrated map.

\subsection{The truncation lag}

\begin{figure}[htbp]
\centering
\includegraphics[width=0.78\textwidth]{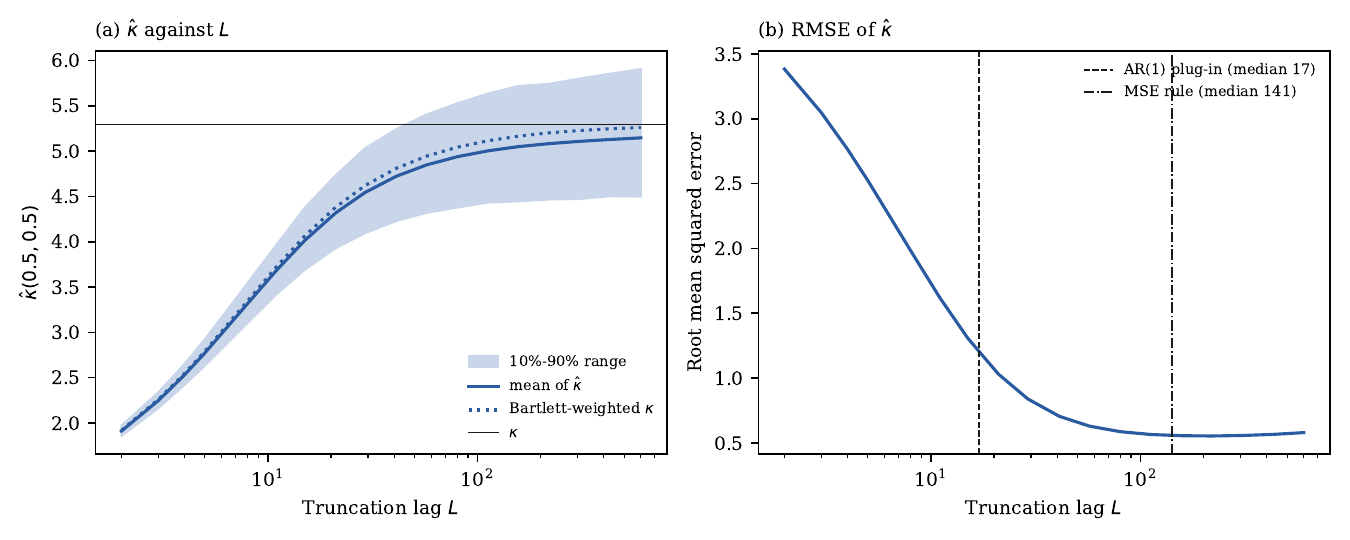}
\caption{Estimates of $\kappa(0.5, 0.5)$ for two independent Gaussian AR(1) series with coefficient $0.9$ and $n = 2{,}000$, against the truncation lag: (a) mean and 10\%--90\% range of $\hat{\kappa}$, the Bartlett-weighted population value, and the true value; (b) root mean squared error, with the median lags selected on the $9 \times 9$ grid by the AR(1) plug-in rule and the MSE rule.}
\label{fig:kappa}
\end{figure}

Figure~\ref{fig:kappa} shows the distribution of $\hat{\kappa}$ at the median, $(u, v) = (0.5, 0.5)$, for two independent Gaussian AR(1) series with coefficient $0.9$ and $n = 2{,}000$, as a function of the truncation lag, in $500$ replications. The true value is $\kappa = 5.29$. The median lag selected on the $9 \times 9$ grid by the AR(1) plug-in rule of Section~\ref{sec:lag} is $17$, and at the nearby lag $L = 15$ the mean of $\hat{\kappa}$ is $4.02$, with almost all of the error due to bias, as the mean is close to the Bartlett-weighted population value. The bias falls quickly as $L$ grows, while the dispersion of $\hat{\kappa}$ grows only slowly, with a standard deviation of $0.27$ at $L = 15$ and $0.50$ at $L = 157$, close to the median lag of $141$ selected by the MSE rule. The root mean squared error is nearly flat between about $L = 100$ and $300$, with its minimum in our replications at about $L = 219$, which is consistent with the value of $165$ given by (\ref{eq:Lopt}), and over this range it is less than half as large as at the AR(1) plug-in lag.

\subsection{Size under serial dependence}

Table~\ref{tab:serial} reports rejection rates of the sup test on a $9 \times 9$ grid for pairs of independent series. We consider Gaussian AR(1) series with coefficients $0.5$, $0.9$ and $0.95$ and $n = 500$ or $2{,}000$, a case with ties, in which the AR(1) series $X_t$ with coefficient $0.9$ is reduced to $10$ distinct values, and a case with a shared deterministic cycle, in which $X_t = 2\cos(2\pi t/24) + \xi_t$ and $Y_t = 2\cos\{2\pi (t - 3)/24\} + \eta_t$, with $\xi_t$ and $\eta_t$ independent Gaussian AR(1) series with coefficient $0.9$ and $n = 2{,}400$. In the last case the marginal distributions of the raw series share the cycle, and the maps are computed from the series standardized within each hour of the day, which is the adjustment of Section~\ref{sec:resampling} with a single factor. We also consider two designs that are difficult for the lag rule of Section~\ref{sec:lag}: AR(1) series with coefficient $-0.9$ and $n = 2{,}000$, whose indicator autocorrelations alternate in sign while $\kappa(0.5, 0.5) = 5.29$, as for the coefficient $0.9$, and two independent series with independent persistent volatilities, each generated as one series of the first design of Section~\ref{sec:serialpower_sec}, whose serial dependence is confined to the corners of the map. We compare five calibrations: the i.i.d.\ standardization with the critical value of Section~\ref{sec:simultaneous}; the lag-adjusted map with Gaussian critical values from $1{,}000$ draws and the AR(1) plug-in lag; the same with the MSE lag; $400$ random circular shifts of the lag-adjusted map with the MSE lag; and $400$ draws of the stationary bootstrap of \citet{politis1994}, applied to each series separately with a mean block length equal to the MSE lag. Each entry is based on $1{,}000$ replications, so that the Monte Carlo standard error is about $0.007$ for a rejection rate of 5\%.

\begin{table}[htbp]
\centering
\caption{Rejection rates of the sup test at the 5\% level for pairs of independent series, $9 \times 9$ grid, $1{,}000$ replications. AR(1): independent Gaussian AR(1) series with coefficient $\beta$. Ties: $X_t$ reduced to $10$ distinct values. Cycle: shared daily cycle, maps of series standardized within hours. Volatility: independent series with independent persistent volatilities. Lags are medians over replications.}
\label{tab:serial}
\small\setlength{\tabcolsep}{4pt}
\begin{tabular}{lrcccccrr}
\toprule
 & & & \multicolumn{2}{c}{Lag-adjusted, Gaussian} & & & \multicolumn{2}{c}{Median lag} \\
\cmidrule(lr){4-5} \cmidrule(lr){8-9}
Model & $n$ & i.i.d. & AR(1) lag & MSE lag & Shifts & Bootstrap & AR(1) & MSE \\
\midrule
AR(1), $\beta = 0.5$ & 500 & 0.100 & 0.056 & 0.049 & 0.045 & 0.042 & 3 & 22 \\
 & 2000 & 0.112 & 0.062 & 0.060 & 0.056 & 0.056 & 5 & 56 \\
AR(1), $\beta = 0.9$ & 500 & 0.770 & 0.140 & 0.069 & 0.042 & 0.048 & 11 & 54 \\
 & 2000 & 0.785 & 0.106 & 0.064 & 0.058 & 0.059 & 17 & 141 \\
AR(1), $\beta = 0.95$ & 2000 & 0.954 & 0.155 & 0.070 & 0.059 & 0.052 & 23 & 168 \\
AR(1), $\beta = -0.9$ & 2000 & 0.461 & 0.176 & 0.056 & 0.055 & 0.049 & 6 & 367 \\
Ties, $\beta = 0.9$ & 2000 & 0.793 & 0.103 & 0.067 & 0.060 & 0.057 & 17 & 141 \\
Cycle, $\beta = 0.9$ & 2400 & 0.774 & 0.100 & 0.069 & 0.071 & 0.060 & 18 & 160 \\
Volatility & 2000 & 0.065 & 0.063 & 0.059 & 0.051 & 0.057 & 1 & 3 \\
\bottomrule
\end{tabular}
\end{table}

The i.i.d.\ calibration rejects in 10\% to 11\% of samples when $\beta = 0.5$, in 77\% to 95\% when $\beta \ge 0.9$, and in 46\% when $\beta = -0.9$. The AR(1) plug-in lag restores the size for $\beta = 0.5$ but rejects in 10\% to 18\% of samples when $\beta \ge 0.9$ or $\beta = -0.9$, as its lag is too short (Section~\ref{sec:lag}). With the MSE lag, which for the AR(1) series with positive coefficients and the cycle design is about five to eleven times longer, the rejection rates fall to between 6.4\% and 7.0\% when $\beta \ge 0.9$ and to between 4.9\% and 6.0\% for $\beta = 0.5$. Circular shifts and the stationary bootstrap, with blocks of the same mean length as the MSE lag, have rejection rates between 4.2\% and 7.1\% in all cases. For $\beta = -0.9$ the MSE lag is long, with a median of $367$, more than twice the value of $L^*$, because the fitted ratio is clipped at $-0.99$ away from the median, and the three calibrations based on the MSE lag reject in 4.9\% to 5.6\% of samples. For the series with independent volatilities, whose serial dependence is confined to the corners of the map, the median MSE lag is only $3$, as expected from Section~\ref{sec:lag}, but the Gaussian calibration still rejects in only 5.9\% of samples, compared with 6.5\% for the i.i.d.\ calibration, so that in this design the short lag costs little. In the design with ties, ties did not affect any of the calibrations, and with a shared daily cycle the maps of the series standardized within hours behave much like those without a cycle. The MSE lag thus removes most of the size distortion of the Gaussian calibration, which remains slightly liberal for very persistent series, while the two resampling procedures are somewhat more accurate in these designs.

\subsection{Power under serial dependence}
\label{sec:serialpower_sec}

Table~\ref{tab:serialpower} compares four tests with $n = 2{,}000$ and the MSE lag: the sup test of the lag-adjusted map with Gaussian and shift critical values, the integrated lag-adjusted map, calibrated by the Gaussian approximation, and Spearman's $\rho_S$, standardized by the Bartlett-type long-run variance of \citet{bartlett1935} computed from the two rank series. In the first design the two series share a persistent stochastic volatility, $X_t = \sigma_t \varepsilon_{1t}$ and $Y_t = \sigma_t \varepsilon_{2t}$, with $\log \sigma_t$ a Gaussian AR(1) process with coefficient $0.98$ and innovation standard deviation $0.07$ and independent standard normal $\varepsilon_{1t}$ and $\varepsilon_{2t}$, so that the series are uncorrelated but dependent in the tails, as returns of two assets exposed to the same volatility. In the second, $Y_t = X_t^2 + 12\,\eta_t$, with $X_t$ and $\eta_t$ independent Gaussian AR(1) series with coefficient $0.5$ and unit variance, and in the third, two Gaussian AR(1) series with coefficient $0.9$ have innovations with correlation $0.15$.

\begin{table}[htbp]
\centering
\caption{Rejection rates at the 5\% level for serially dependent series, $n = 2{,}000$, $9 \times 9$ grid, MSE lag, $1{,}000$ replications. SUP: sup test of the lag-adjusted map; L2: integrated lag-adjusted map; RHO: Spearman's $\rho_S$ with a Bartlett-type long-run variance.}
\label{tab:serialpower}
\begin{tabular}{lcccc}
\toprule
Model & SUP, Gaussian & SUP, shifts & L2, Gaussian & RHO \\
\midrule
Independence, AR(1), $\beta = 0.9$ & 0.067 & 0.057 & 0.057 & 0.059 \\
Common stochastic volatility & 0.687 & 0.677 & 0.527 & 0.058 \\
$Y_t = X_t^2 + 12\,\eta_t$ & 0.596 & 0.584 & 0.557 & 0.052 \\
Correlated innovations, $\beta = 0.9$ & 0.526 & 0.481 & 0.607 & 0.619 \\
\bottomrule
\end{tabular}
\end{table}

Under independence all four tests reject in 5.7\% to 6.7\% of samples. Against the common volatility the sup test rejects in 68\% to 69\% of samples with either calibration and the integrated map in 53\%, while $\rho_S$ rejects in 5.8\%, essentially its size, and against the nonmonotone alternative the rates are about 60\%, 56\% and 5.2\%. Against monotone dependence $\rho_S$ and the integrated map are more powerful, at 62\% and 61\%, than the sup test, at 53\% and 48\%. As for i.i.d.\ data, the lag-adjusted map detects tail and nonmonotone dependence between persistent series that a correctly calibrated rank correlation misses entirely.

\subsection{Shared seasonal cycles}
\label{sec:seasonal_sim}

The last two designs reproduce the calendar of the application in Section~\ref{sec:application}. On the $25{,}846$ hourly time stamps of our sample we generate $X_t = s(t) + \xi_t$ and $Y_t = s(t - 2) + \eta_t$, where $\xi_t$ and $\eta_t$ are independent Gaussian AR(1) series with unit variance and coefficient $\beta = 0.95$ or $0.98$, so that the two series are independent apart from the shared deterministic seasonal pattern $s$. In design (a), $s(t) = 1.5\cos(2\pi h_t/24) + 0.8\, w_t + \cos(2\pi d_t/365.25)$, with $h_t$ the hour, $w_t$ a weekend indicator and $d_t$ the day of the year. In design (b) the amplitude of the daily cycle changes with the season, as the daily profile of electricity load does, with $1.5\cos(2\pi h_t/24)$ multiplied by $1 + 0.5\cos(2\pi d_t/365.25)$. Table~\ref{tab:seasonal} reports rejection rates of the lag-adjusted sup test on the $19 \times 19$ grid, with the MSE lag, Gaussian critical values from $2{,}000$ draws and $400$ random circular shifts, and the average lag-adjusted cell, for maps of the raw series and of five adjusted versions, namely ranks and standardized values within the $1{,}728$ cells defined by the hour, the weekend indicator and the month of the sample, the additive model of Section~\ref{sec:resampling} with hour-by-weekend and month-of-sample effects, without and with two annual harmonics, and the model used in the application, which replaces hour by weekend with hour by weekend by calendar month and includes the harmonics. Panel (b) omits the raw series and the ranks.

\begin{table}[htbp]
\centering
\caption{Rejection rates of the lag-adjusted sup test at the 5\% level, and average lag-adjusted cell ($\bar{Z}$), for independent series that share a deterministic seasonal pattern, on the calendar of the NYISO application ($n = 25{,}846$), $19 \times 19$ grid, MSE lag, $400$ replications in panel (a) and $300$ in panel (b). Cells: hour by weekend by month of the sample. Additive: hour-by-weekend and month-of-sample effects. Harmonics: two annual harmonics. Interactions: hour by weekend by calendar month, and month-of-sample effects. The Monte Carlo standard error of $\bar{Z}$ for the adjusted maps is about $0.04$.}
\label{tab:seasonal}
\small
\begin{tabular}{lcccccc}
\toprule
 & \multicolumn{3}{c}{$\beta = 0.95$} & \multicolumn{3}{c}{$\beta = 0.98$} \\
\cmidrule(lr){2-4} \cmidrule(lr){5-7}
Map & Gaussian & Shifts & $\bar{Z}$ & Gaussian & Shifts & $\bar{Z}$ \\
\midrule
\multicolumn{7}{l}{\emph{(a) Additive seasonal pattern}} \\
Raw series & 1.000 & 0.988 & 7.72 & 1.000 & 0.920 & 7.22 \\
Ranks within cells & 0.303 & 0.223 & 0.48 & 0.220 & 0.168 & 0.32 \\
Standardized within cells & 0.073 & 0.065 & 0.32 & 0.095 & 0.070 & 0.21 \\
Additive & 0.085 & 0.063 & 0.30 & 0.068 & 0.048 & 0.19 \\
Additive, harmonics & 0.068 & 0.073 & $-$0.01 & 0.050 & 0.038 & $-$0.03 \\
Interactions, harmonics & 0.070 & 0.060 & 0.00 & 0.058 & 0.045 & $-$0.03 \\
\addlinespace
\multicolumn{7}{l}{\emph{(b) Daily profile changing with the season}} \\
Standardized within cells & 0.097 & 0.090 & 0.39 & 0.087 & 0.073 & 0.24 \\
Additive & 0.970 & 0.370 & 3.15 & 0.833 & 0.273 & 2.52 \\
Additive, harmonics & 0.940 & 0.230 & 2.91 & 0.787 & 0.213 & 2.35 \\
Interactions, harmonics & 0.077 & 0.073 & 0.09 & 0.083 & 0.070 & 0.02 \\
\bottomrule
\end{tabular}
\end{table}

The maps of the raw series reject in almost every sample, as the marginal distributions of the two series share the time variation of the cycle, so that these maps cannot address dependence beyond it. Ranks within cells reject in 17\% to 30\% of samples, because of the bias described in Section~\ref{sec:resampling}. In design (a) all other adjustments reject in 3.8\% to 9.5\% of samples, but only the two models with annual harmonics give centered maps. Month effects remove only the monthly mean of the annual cycle, and its variation within each month, which the two series share, gives an average cell of $0.2$ to $0.3$. In design (b) the additive models, which assume the same daily profile throughout the year, leave a large shared component in the residuals and reject in 79\% to 97\% of samples with Gaussian critical values, while the model with interactions rejects in 7.0\% to 8.3\% and is nearly centered, with an average cell of $0.09$ and $0.02$ against a standard error of about $0.04$. The small bias for $\beta = 0.95$ arises because this model does not capture the change of the daily profile within each month. Standardization within cells, which also lets the daily profile change from month to month, rejects in 7.3\% to 9.7\% of samples, with a small bias from the variation of the annual cycle within months. The Monte Carlo standard error of a rejection rate of 5\% is $0.011$ in panel (a) and $0.013$ in panel (b). A seasonal model that captures the shared pattern thus gives rejection rates of 3.8\% to 8.3\%, so that the simultaneous critical values of adjusted maps are at most moderately liberal, while a misspecified model can bias the map severely. The median $\hat{\kappa}$ of the adjusted maps, about $8$ for $\beta = 0.95$ and $15$ to $18$ for $\beta = 0.98$, is of the same order as the values of $15$ to $21$ for the hourly maps in the application.

\section{Electricity prices in New York}
\label{sec:application}

\subsection{Data}

Wholesale electricity in New York is traded in a day-ahead market operated by NYISO, which sets hourly locational marginal prices (LMPs) for each of its eleven load zones. Prices are driven by demand, by weather and by the cost of fuel, of which natural gas is the most important in New York \citep[for a review see][]{weron2014}, and all of these series are persistent and seasonal.

We use hourly day-ahead LMPs, in dollars per megawatt-hour, for four zones: West (zone A), North (D), Capital (F) and New York City (J). For each zone we also use the NYISO day-ahead forecast of zonal load, and for New York City the weighted average forecast temperature across the zone, based on forecasts of the European Centre for Medium-Range Weather Forecasts (ECMWF), and the daily TETCO M3 natural gas price index, a reference price for gas delivered to the New York City area. The sample runs from the first hour of January 1, 2022 to the first hour of December 13, 2024, giving $25{,}846$ hourly observations of price and load in each zone and $25{,}798$ observations of temperature, which end two days earlier.\footnote{The hourly series are recorded in local time, the three hours lost at the switches to daylight saving time are treated as contiguous, and the hour repeated at each switch back appears once.} The gas index is set once for each delivery day, and in our data the value in effect from 11:00 on a given day is the index for gas delivered on that day. We relate this value to the daily average day-ahead price over the same day, which gives $1{,}077$ daily observations. The index traded before a weekend or a holiday applies to several delivery days, so that the daily values form only $726$ runs of identical values, and they contain only $494$ distinct values. The period includes the large increase in gas prices in 2022, and the gas index has a median of about $\$2.05$ and a maximum of $\$35.61$ per MMBtu. The data and the code that reproduces our results are available in the Supplementary Material and in a public repository\if1\anon~\citep{medovikov2026data}\fi.

\subsection{Raw maps and seasonality}

\begin{figure}[htbp]
\centering
\includegraphics[width=\textwidth]{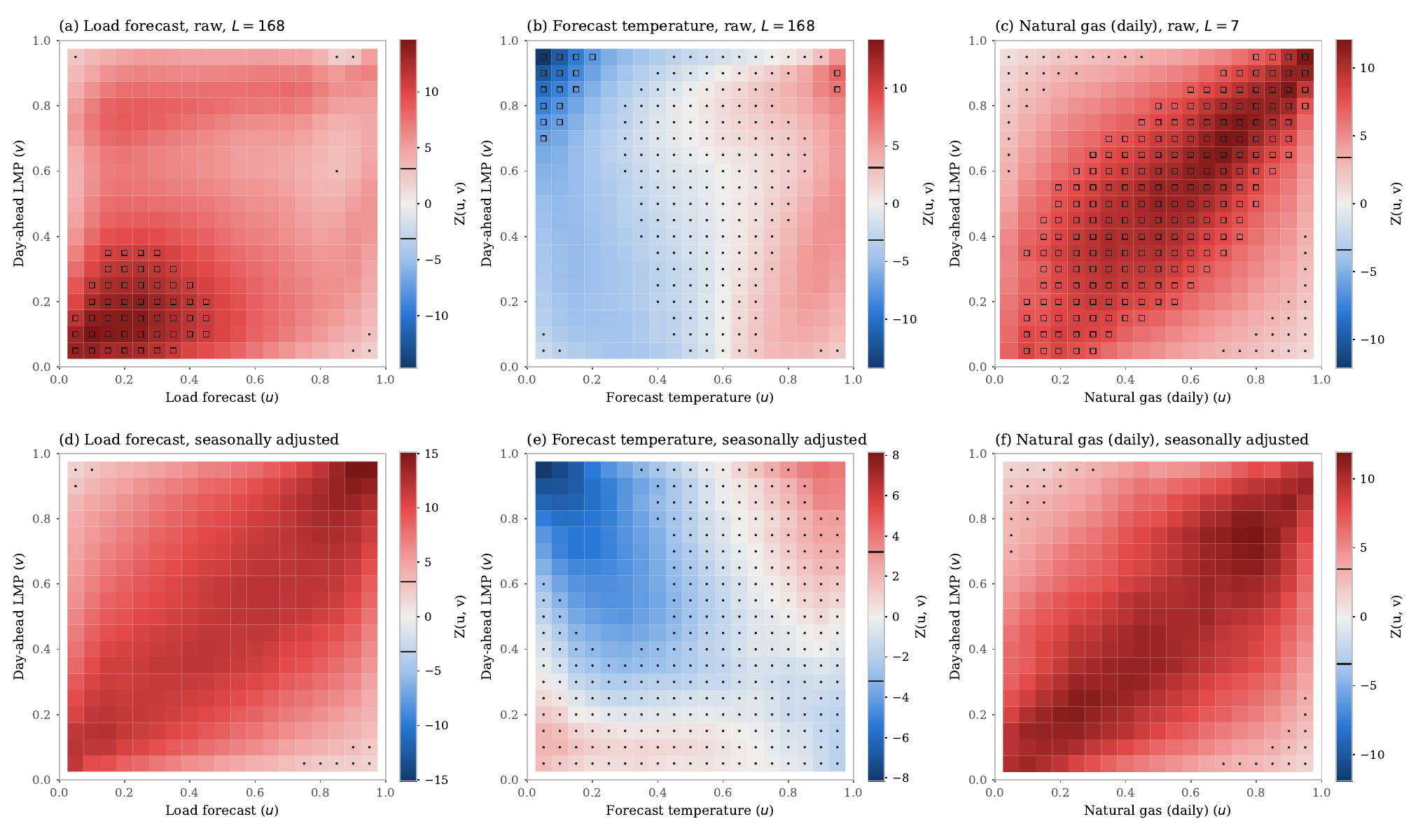}
\caption{Lag-adjusted dependence maps of the New York City day-ahead LMP against the day-ahead load forecast, the forecast temperature and the TETCO M3 gas price index for the delivery day. Top row: raw series, truncation lag of one week. Bottom row: seasonally adjusted series, MSE-optimal truncation lag. Dots mark cells that are not significant at the simultaneous 5\% level under the Gaussian calibration. In the top row, squares mark cells that are significant under the circular-shift calibration; in the bottom row the two calibrations nearly agree (Table~\ref{tab:lags}).}
\label{fig:nyc}
\end{figure}

The top row of Figure~\ref{fig:nyc} shows the maps of the New York City day-ahead price against its three drivers, computed from the raw series with a truncation lag of one week ($L = 168$ hours, or $7$ days for gas). The load map is positive throughout and strongest in the joint lower tail, the temperature map changes sign, with cold weather associated with high prices, and the gas map is strongest along the diagonal. It is less clear, however, which of these features are significant.

Table~\ref{tab:lags} shows that for the raw series this question has no reliable answer. The median $\hat{\kappa}$ of the load map grows from $6.2$ at $L = 24$ to $112$ at $L = 2{,}000$, and that of the temperature map from $11.5$ to $237$, with no sign of convergence, as described in Section~\ref{sec:resampling} for series with shared deterministic cycles. The two calibrations also disagree. At $L = 168$, the Gaussian critical value for the load map is $3.12$, while the critical value from circular shifts is $10.40$, so that $354$ of the $361$ cells are significant under the first and $49$ under the second. For temperature the critical values are $3.13$ and $6.73$, and for gas $3.40$ and $6.93$. The disagreement is caused by the shared cycles. For load, the median of $M_n$ over shifts that are multiples of $24$ hours, which keep the daily cycles of load and price aligned and so reproduce their common variation, is $9.1$, compared with $4.7$ over shifts that differ from a multiple of $24$ hours by $12$ hours. For temperature, shifts that are multiples of $24$ hours within $15$ days of half a year, which pair winter temperatures with summer prices, give a median of $6.8$, compared with $3.9$ for such shifts within $15$ days of one year.

\begin{table}[htbp]
\centering
\caption{New York City maps from raw and seasonally adjusted series: median $\hat{\kappa}$ over the grid and largest absolute cell $M_n$ for several truncation lags $L$, and simultaneous 5\% critical values from the Gaussian approximation ($c_{\mathrm{G}}$) and from all $n - 2m + 1$ circular shifts ($c_{\mathrm{S}}$). The lags $L_1, \ldots, L_4$ are $24$, $168$, $720$ and $2{,}000$ hours for load and temperature, and $1$, $7$, $30$ and $90$ days for gas. Critical values for the raw series use $L = 168$ hours ($7$ days for gas), and for the adjusted series the MSE-optimal lag; the MSE rule is not applied to the raw series, whose long-run variance is not defined.}
\label{tab:lags}
\footnotesize\setlength{\tabcolsep}{3pt}
\begin{tabular}{llccccccc}
\toprule
 & & \multicolumn{5}{c}{median $\hat{\kappa}$ ($M_n$)} & & \\
\cmidrule(lr){3-7}
Driver & Series & $L_1$ & $L_2$ & $L_3$ & $L_4$ & MSE lag & $c_{\mathrm{G}}$ & $c_{\mathrm{S}}$ \\
\midrule
Load & Raw & 6.2 (28.5) & 23.7 (14.7) & 69.8 (8.7) & 112.2 (6.8) & -- & 3.12 & 10.40 \\
 & Adjusted & 9.0 (19.7) & 17.9 (15.6) & 20.4 (15.1) & 21.6 (14.9) & 20.7 (15.1) & 3.20 & 3.42 \\
\addlinespace
Temperature & Raw & 11.5 (24.0) & 50.3 (14.2) & 141.9 (10.6) & 236.7 (9.7) & -- & 3.13 & 6.73 \\
 & Adjusted & 8.4 (9.8) & 14.0 (8.4) & 15.4 (8.2) & 16.0 (8.1) & 15.6 (8.1) & 3.21 & 3.31 \\
\addlinespace
Gas (daily) & Raw & 1.6 (21.3) & 4.1 (12.1) & 9.4 (9.5) & 14.5 (8.9) & -- & 3.40 & 6.93 \\
 & Adjusted & 1.3 (15.6) & 1.8 (13.0) & 2.1 (12.1) & 2.2 (11.8) & 2.2 (11.9) & 3.43 & 3.67 \\
\bottomrule
\end{tabular}
\end{table}

\subsection{Seasonally adjusted maps}

The bottom row of Figure~\ref{fig:nyc} shows the maps of the seasonally adjusted series, using the adjustment of Section~\ref{sec:resampling} with the hour of the day combined with a weekend indicator and the calendar month ($576$ levels), the month of the sample ($36$ levels) and two annual harmonics, and for the daily series the weekend indicator combined with the calendar month, the month of the sample and the harmonics. The adjusted maps describe, for example, whether a load forecast that is high for its hour, type of day and season coincides with a price that is high for its hour, type of day and season. Their estimated long-run variance is much more stable than that of the raw maps. The median $\hat{\kappa}$ of the adjusted load map is $17.9$ at $L = 168$, $20.4$ at $L = 720$ and $21.6$ at $L = 2{,}000$, that of the temperature map $14.0$, $15.4$ and $16.0$, and that of the gas map changes little beyond a lag of one month. The MSE rule selects lags of $955$ hours for load, $954$ hours for temperature and $62$ days for gas, and the Gaussian and shift critical values nearly agree, at $3.20$ and $3.42$ for load, $3.21$ and $3.31$ for temperature, and $3.43$ and $3.67$ for gas, so that the two calibrations mark almost the same cells as significant, $351$ and $349$ for load, $84$ and $83$ for temperature, and $331$ and $328$ for gas. Even after adjustment, the i.i.d.\ standardization would overstate the cells of the hourly maps by a factor of about four, the square root of the median $\hat{\kappa}$.

\begin{table}[htbp]
\centering
\caption{Selected cells $Z$ of the adjusted maps of the New York City price against its three drivers (left) and of the zonal prices against load (right), and Spearman's $\rho_S$ of adjusted load and price in New York City, under three seasonal models: the model used in Figures~\ref{fig:nyc} and \ref{fig:zones} (Main); the additive model of Section~\ref{sec:seasonal_sim}, with hour-by-weekend and month-of-sample effects only, or weekend and month-of-sample effects for gas (Add.); and standardization within the $1{,}728$ cells defined by hour, weekend and month of the sample, or $72$ cells for gas (Cells). LL: $(0.05, 0.05)$; UU: $(0.95, 0.95)$; LU: $(0.05, 0.95)$. Bottom row: number of significant cells of the North map, out of $19$, in the row $v = 0.05$ under the Gaussian calibration.}
\label{tab:sens}
\footnotesize
\begin{tabular}{llccc@{\hspace{1.2em}}c@{\hspace{1.2em}}llccc}
\toprule
N.Y.C. & & Main & Add. & Cells & & Load & & Main & Add. & Cells \\
\midrule
Load & LL & 11.7 & 17.1 & 12.7 & & West & LL & 9.0 & 15.9 & 11.4 \\
 & UU & 15.1 & 19.3 & 15.4 & &  & UU & 11.6 & 17.2 & 13.8 \\
 & $\rho_S$ & 0.51 & 0.61 & 0.61 & & Capital & LL & 9.4 & 13.0 & 11.2 \\
Temperature & LU & $-$8.1 & $-$9.4 & $-$10.3 & &  & UU & 14.4 & 20.8 & 15.9 \\
 & UU & 4.0 & 5.4 & 5.3 & & North & LL & 3.1 & 6.8 & 4.5 \\
Gas & LL & 10.0 & 6.6 & 6.4 & &  & UU & 10.0 & 14.6 & 11.3 \\
 & UU & 9.6 & 9.1 & 8.7 & &  & Bottom row & 0 & 17 & 2 \\
\bottomrule
\end{tabular}
\end{table}

Interestingly, seasonal adjustment reverses one of the conclusions suggested by the raw maps, while other features of the adjusted maps depend on the seasonal model. Table~\ref{tab:sens} reports key statistics under two alternatives, namely the additive model of Section~\ref{sec:seasonal_sim}, which ignores the change of the daily profile with the season and has no harmonics, and standardization within the cells defined by hour, weekend and month of the sample. In the raw load map the joint lower tail is much stronger than the joint upper tail, with $Z = 13.3$ at $(0.05, 0.05)$ and $5.1$ at $(0.95, 0.95)$, which would suggest that low load reliably signals low prices while high load signals high prices much less reliably. Part of this difference comes from the long-run variance, which is larger in the upper corner, and the effect sizes $Z_n/\sqrt{n}$, which do not depend on it, are $0.26$ and $0.16$. After adjustment the joint upper tail is the stronger of the two under all three seasonal models, with $Z = 15.1$ in the upper and $11.7$ in the lower tail under the main model, or effect sizes of $0.31$ and $0.24$, while $\hat{\kappa}$ is nearly the same in the two corners. The reversal comes mostly from the upper tail. Under the three seasonal models the effect size in the lower tail is between $0.24$ and $0.29$, close to its raw value, while in the upper tail it is between $0.31$ and $0.36$, about twice its raw value. In the raw series the highest prices and the highest loads tend to occur at different times, as $84\%$ of the hours with prices in their top $5\%$ fall in 2022, when gas prices were several times higher than in 2023 and 2024, and most of these in its winter months, whereas the hours with load in its top $5\%$ fall almost entirely between June and September and are spread over the three years. The asymmetry in the raw map therefore appears to be largely an effect of seasonal and slow-moving variation in prices, which the adjustment by calendar month and month of the sample removes. The size of the cells depends on the seasonal model, however, and for New York City the additive model gives values that are a quarter to a half larger.

The adjusted temperature map is negative in the upper-left corner, where it reaches $-8.1$ at $(0.05, 0.95)$, so that hours that are cold for their time of year are over-represented among hours with high prices. It is positive near the upper-right corner, where it equals $4.0$ at $(0.95, 0.95)$ and $4.2$ at $(0.90, 0.95)$, so that unusually hot hours are also associated with high prices, but much less strongly, and for prices above their median the map changes sign at about the 55th to 80th percentile of the adjusted temperature. These features of the temperature map hold, qualitatively, under all three models. The adjusted gas map is positive throughout, with both joint tails significant under every model, but their relative strength depends on the model, with $Z = 10.0$ in the joint lower tail and $9.6$ in the joint upper tail under the main model, compared with about $6.5$ and $9$ under the alternatives, and we do not interpret this difference. The median $\hat{\kappa}$ of the gas map, $2.2$, is much smaller than for the raw series, as the adjustment by month removes the slow movements of both prices during the 2022 gas price shock.

\subsection{Differences between zones}

\begin{figure}[htbp]
\centering
\includegraphics[width=\textwidth]{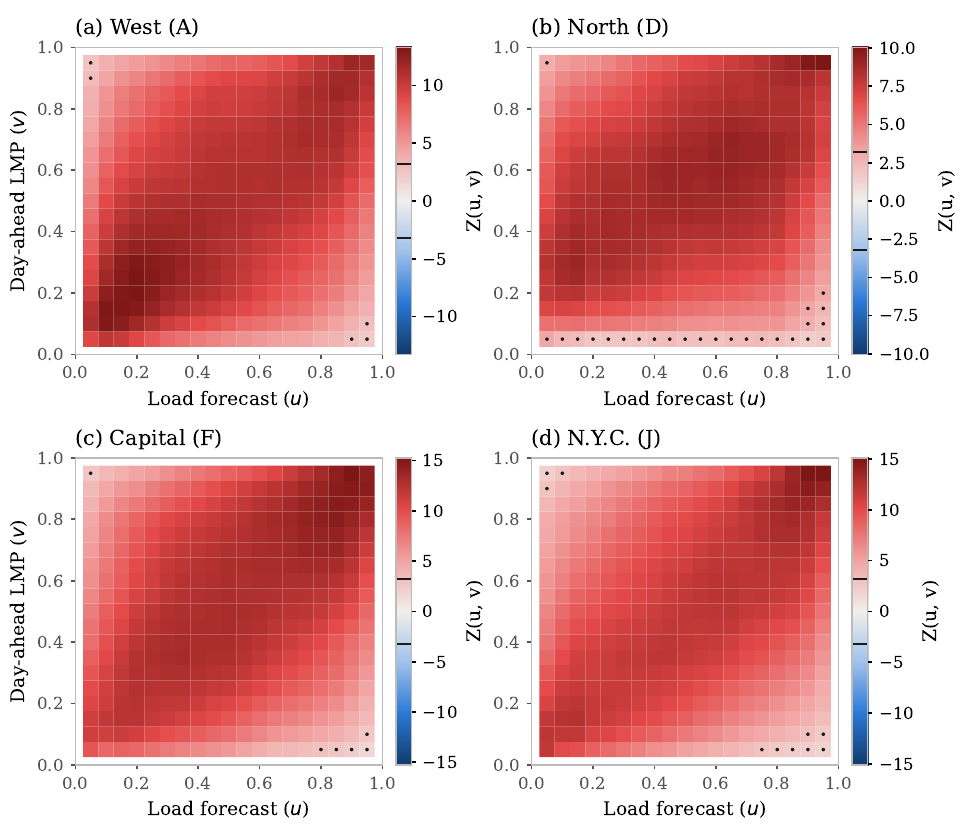}
\caption{Seasonally adjusted, lag-adjusted dependence maps of the day-ahead LMP against the day-ahead load forecast in four NYISO zones. Dots mark cells that are not significant at the simultaneous 5\% level under the Gaussian calibration. The color scales differ across panels.}
\label{fig:zones}
\end{figure}

Figure~\ref{fig:zones} shows the adjusted maps of price against load for the four zones. Under all three seasonal models the joint upper tail is stronger than the joint lower tail in every zone, with $Z = 11.6$ and $9.0$ in West, $14.4$ and $9.4$ in Capital, and $10.0$ and $3.1$ in North under the main model. The North zone differs from the others, with a much weaker lower tail. In its raw map with $L = 168$, not shown, only $4$ of the $19$ cells in each of the two bottom rows, which correspond to prices in the lowest decile, or below about $\$12.70$ per megawatt-hour, are significant. After adjustment none of the $19$ cells in the bottom row is significant under either calibration, while $17$ and $16$ are significant in the second row, so that the lowest $5\%$ of prices in the North zone appear to be unrelated to load. This conclusion depends on modeling the change of the daily profile with the season, as standardization within cells gives a similar result, while the additive model marks $17$ cells of the bottom row as significant. Spearman's $\rho_S$ shows the effect of the seasonal model on a single summary of the association. In New York City it equals $0.42$ for the raw series and between $0.51$ and $0.61$ for the adjusted series, so that seasonality hides part of the association between load and price there. In the other zones the effect depends on the model, with values below the raw values of $0.54$ in West, $0.41$ in North and $0.58$ in Capital under the main model, at $0.43$, $0.35$ and $0.49$, and close to or slightly above them under the other two.

\section{Computation and software}
\label{sec:software}

The methods in this paper are implemented in \if1\anon the Python package \texttt{dependence-maps}, version 0.2.0, available from the Python Package Index and at \url{https://github.com/Brainologist/dependence-maps}, which is imported as \texttt{depmaps}\else a Python package, version 0.2.0, which is imported as \texttt{depmaps} and whose name and repository are withheld for anonymous review\fi. A seasonally adjusted, lag-adjusted map with simultaneous critical values, with the seasonal model of Section~\ref{sec:application}, is obtained with two calls,
\begin{verbatim}
import depmaps
dm = depmaps.dependence_map(x, y, grid=19, serial="hac",
         strata=[hour_weekend_month, year_month],
         regressors=depmaps.fourier(day_of_year, 365.25, 2))
dm.simultaneous_band(alpha=0.05, method="gaussian")
\end{verbatim}
after which \texttt{dm.plot()} draws the map in the form used in this paper. The map follows from a single product of the two indicator matrices, and the autocorrelations and cross-covariances of the indicator series are computed by the fast Fourier transform, so that long truncation lags add little to the cost, while the eigendecomposition of the $gh \times gh$ HAC covariance matrix limits the grid to about $50 \times 50$. The truncation lag defaults to the MSE rule of Section~\ref{sec:lag}, and the package also provides the AR(1) plug-in rule, permutation and circular-shift critical values, the seasonal adjustment of Section~\ref{sec:resampling}, and samplers for the copula examples of Figure~\ref{fig:copulas}, while the simulation designs of Section~\ref{sec:simulation} and the stationary bootstrap are part of the replication code.

\section{Discussion}
\label{sec:discussion}

Each cell of a dependence map has an interpretation that does not require knowledge of copulas, as a correlation between two binary variables scaled by the square root of the sample size. For time series, however, the map can be read reliably only if its variance is estimated well. On the theoretical front, we have shown that this variance has a simple Bartlett-type form, and we have argued, and illustrated in simulations, that its estimator benefits from much longer truncation lags than are usual in HAC estimation. We have also argued that shared deterministic cycles prevent its estimation, while seasonal adjustment of both series largely, but not fully, restores the calibration in our simulations. On the empirical front, seasonal adjustment changes the conclusions about the shape of the relationship between load and price in our application.

The approach has, in our view, several limitations. The map describes cumulative rather than local dependence, as each cell is based on the quadrants defined by a point, and finer grids give more detail but raise the simultaneous critical value. Our lag rule relies on a geometric approximation of the indicator autocorrelations and on the median over the grid, it is not covered by our asymptotic theory, and it can select too short a lag when the serial dependence is confined to a few cells of the map, while the lag-adjusted Gaussian calibration remains somewhat oversized for very persistent series in our simulations. The circular-shift procedure, which performed well in our simulations when no cycles are present, is not covered by our theory, although related shift tests have formal guarantees \citep{chwialkowski2014,harris2020}. Finally, seasonal adjustment changes the question that the map answers, from total dependence to dependence beyond the seasonal pattern. The adjusted maps are centered only if the seasonal model captures the shared cycles, their simultaneous critical values were somewhat liberal in our simulations, and some of their features in our application depend on the choice of the seasonal model, which is a modeling decision.

Going forward, several extensions appear worthwhile. The covariance results of Section~\ref{sec:serial} apply without change to maps of $X_{t - k}$ against $Y_t$ for a fixed lag $k$, which would complement the cross-quantilogram of \citet{han2016} with a null distribution under independence of the two series, and maps conditional on a covariate could replace the seasonal adjustment used here. Data-driven choices of the grid would make the maps easier to use in small samples. Finally, the map extends naturally to random vectors, by replacing the indicators of univariate quantiles with indicators of multivariate orthants, in the spirit of the vector dependence measure of \citet{medovikov2017} and of the multivariate extension of $q$ in \citet{cmiel2026}, which we leave for future work.

\section*{Funding}
The author received no external funding for this research.

\section*{Disclosure statement}
The author reports there are no competing interests to declare.

\section*{Declaration of generative AI use}
In preparing this work the author used Claude Opus 5.5 (Anthropic) to assist with drafting and editing text, checking references, and writing, testing and running the Python code for the software package, the simulations and the figures. The tool was used to speed up programming and the preparation of the manuscript. The author reviewed and revised all text and code, and all reported results are produced by the code in the replication material, which reproduces them exactly. The author takes full responsibility for the content of the article.

\section*{Data availability statement}
The data that support the findings of this study are openly available \if1\anon in Zenodo at \url{https://doi.org/10.5281/zenodo.24093674} \citep{medovikov2026data}\else in a public repository (identifier withheld for anonymous review)\fi, together with the code that reproduces the results. They were derived from the following publicly available resources: day-ahead locational marginal prices and day-ahead load forecasts published by NYISO at \url{https://mis.nyiso.com}, temperature forecasts of the European Centre for Medium-Range Weather Forecasts (\url{https://www.ecmwf.int}), and the TETCO M3 natural gas price index, which is available from market data services such as Barchart (\url{https://www.barchart.com}).

\bigskip
\begin{center}
{\large\bf SUPPLEMENTARY MATERIAL}
\end{center}

\begin{description}
\item[Python package:] \if1\anon \texttt{dependence-maps}, version 0.2.0, implementing the methods of the paper, with tests and the copula examples of Figure~\ref{fig:copulas}, available at\\ \url{https://github.com/Brainologist/dependence-maps}.\else the package of Section~\ref{sec:software}, version 0.2.0, implementing the methods of the paper, with tests and the copula examples of Figure~\ref{fig:copulas} (repository withheld for anonymous review).\fi
\item[Proofs:] proofs of Propositions~\ref{prop:phi}--\ref{prop:consistency} and the derivation of (\ref{eq:Lopt}) (PDF file).
\item[Data:] the hourly series used in Section~\ref{sec:application}, with a description of their sources and format (CSV files).
\item[Replication code:] scripts reproducing the simulation results of Section~\ref{sec:simulation}, including Tables~\ref{tab:serial}--\ref{tab:seasonal} and Figure~\ref{fig:kappa}, and the figures, tables and sensitivity results of Section~\ref{sec:application} (Python files).
\end{description}

\bibliographystyle{agsm}
\bibliography{references}

\end{document}